\documentclass[aps,prb,twocolumn,superscriptaddress,floatfix]{revtex4-2}
\usepackage{amsmath,amssymb,bm}
\usepackage{graphicx}
\usepackage[colorlinks=true,linkcolor=blue,citecolor=blue,urlcolor=blue]{hyperref}

\begin{document}

\title{Generalized Bloch Dynamics of Dissipative Two-Level Systems in Molecular and Condensed Matter Physics}

\author{Valentyna Sirenko}
\thanks{ORCID: \href{https://orcid.org/0000-0002-1143-9911}{0000-0002-1143-9911}}
\email{sirenko@ilt.kharkov.ua}
\affiliation{B. Verkin Institute for Low Temperature Physics and Engineering of the National Academy of Sciences of Ukraine, 47 Nauky Ave., Kharkiv 61103, Ukraine}

\begin{abstract}
Relaxation in single-molecule magnets, spin qubits, spin-correlated radical pairs and heterogeneous condensed matter is often organized around two metastable or coherently coupled configurations. We develop a common effective description that distinguishes internal population exchange, quantum coherence, irreversible escape and heterogeneity of relaxation rates. Starting from a completely positive master equation with explicit absorbing product states, we obtain a four-component Bloch generator for a subnormalized two-level density operator. Its physical domain is a truncated cone defined by the population remaining in the selected subspace, rather than a fixed-radius Bloch ball. The generator retains coherent mixing about an arbitrary axis and distinguishes state-selective escape from longitudinal spin relaxation. A reduced singlet--triplet model yields a closed expression for integrated reaction yields in the presence of detuning, dephasing and unequal recombination rates. For classical bistable defects, the diagonal sector reduces to population kinetics; dislocation anelasticity and vortex creep illustrate the limitations of this local approximation. An ensemble of such relaxators with a distribution of activation barriers can display nonexponential relaxation without requiring microscopic non-Markovian dynamics. In particular, an exponential barrier distribution gives an asymptotic relaxation-rate exponent that increases linearly with temperature. Approximate reanalysis of published data for $\mathrm{Pr}_{0.4}\mathrm{Bi}_{0.3}\mathrm{Ca}_{0.3}\mathrm{MnO}_3$ yields a characteristic barrier-distribution scale of order $5\text{--}6~\mathrm{meV}$, distinct from the reported early-stage activation energy of $1.1~\mathrm{meV}$. Fits to the published $30~\mathrm{K}$ relaxation curve favor broad-rate descriptions over a single exponential but do not uniquely distinguish competing distributions. The proposed framework provides a controlled classification of effective two-state relaxators and identifies experimentally testable boundaries of their analogy, without assuming a common microscopic bath or universal relaxation mechanism.

\vspace{1em}
\noindent\textbf{Keywords:} open quantum systems; Bloch equations; single-molecule magnet; spin-correlated radical pairs; magnetic relaxation; activation barriers; vortex creep; dislocation relaxation.
\end{abstract}

\maketitle

\section{Introduction}
The design of magnetic molecular materials and the interpretation of relaxation in heterogeneous solids share a recurring problem: a small number of experimentally relevant configurations interact with many environmental degrees of freedom. In single-molecule magnets, the configurations may be associated with opposite magnetization orientations; in a molecular spin qubit, they form a computational doublet; in spin chemistry, singlet and triplet character determines the probability of different reaction products. In low-temperature condensed matter, metastable configurations can instead be associated with pinned dislocations, vortex segments or magnetic clusters. The analogy between these systems is particularly attractive when anisotropy, competing interactions and coupling to lattice distortions shape their energy landscapes \cite{ref1,ref2,ref3,ref4}. It is nevertheless necessary to distinguish an analogy between reduced kinetic equations from equivalence of microscopic physical processes.

The dissipative two-state system is an established paradigm, not a new microscopic theory. The spin-boson model provides a systematic reduction of certain tunneling problems to a quantum doublet coupled to a bath of harmonic oscillators \cite{ref5}. The Caldeira--Leggett formulation explains how environmental dissipation modifies tunneling of a collective coordinate \cite{ref6}. The Gorini--Kossakowski--Sudarshan--Lindblad (GKSL) framework gives the structure of completely positive, trace-preserving Markovian evolution \cite{ref7,ref8,ref9}. Spin-selective reactions motivate a different but related problem: the state of a selected reactant manifold loses trace as probability flows into product states \cite{ref10,ref11}. Finally, a spatially heterogeneous ensemble of local relaxators can exhibit nonexponential macroscopic kinetics even if its elementary constituents are individually Markovian.

These observations motivate a hierarchical construction. The first level describes a genuine quantum doublet, with a Hamiltonian, internal relaxation and explicit irreversible loss. The second level is its classical population sector, applicable to configurational kinetics when coherent off-diagonal components are not experimentally relevant. The third level describes a distribution of local rates or barriers; it is essential when a single relaxation time cannot represent a macroscopic specimen. A common language at these three levels permits direct comparisons of observables and consistency tests, while preserving the system-dependent physics required to determine individual rates.

The present work has four specific aims. First, we establish a physical four-dimensional state domain and a Bloch generator that preserves it. Second, we derive and analyze an integrated singlet--triplet reaction yield, illustrating the consequences of transverse coherent mixing and differential escape. Third, we identify the conditions under which classical defect relaxation is captured by the population block and when additional nonlinear dynamics or rate distributions are indispensable. Fourth, we revisit the published two-stage magnetization relaxation of a Bi-substituted manganite \cite{ref19} using the ensemble description. The individual mathematical ingredients are established; the contribution here is their explicitly constrained combination, the associated diagnostic tests and the application to this relaxation dataset.

\section{Subnormalized two-level dynamics}
\subsection{State space and physical meaning of trace}
Let $\mathcal{H}_2=\mathrm{span}\{|0\rangle,|1\rangle\}$ be a selected two-state manifold with orthogonal projector $P$. If $\rho_S$ describes a larger system, the unnormalized block $\rho=P\rho_S P$ acts on $\mathcal{H}_2$. It has the representation
\begin{equation}
\rho=\frac{1}{2}\left(r_0 I + \mathbf{r}\cdot\boldsymbol{\sigma}\right)=\frac{1}{2}\begin{pmatrix} r_0+r_z & r_x-ir_y \\ r_x+ir_y & r_0-r_z \end{pmatrix}.
\end{equation}
Here $\boldsymbol{\sigma}=(\sigma_x,\sigma_y,\sigma_z)$ denotes the Pauli matrices, $r_0=\mathrm{Tr}\,\rho$ is the occupation of the retained manifold, and $\mathbf{r}=(r_x,r_y,r_z)$ is an unnormalized Bloch vector. The eigenvalues of $\rho$ are $(r_0\pm|\mathbf{r}|)/2$. Thus the necessary and sufficient conditions for a subnormalized physical state are
\begin{equation}
0\le r_0\le 1, \qquad |\mathbf{r}|\le r_0.
\end{equation}
For every fixed nonzero $r_0$, the section of this domain is a ball of radius $r_0$; the complete four-dimensional domain is a truncated positive cone. We refer to this state-space representation as the generalized molecular Bloch ball, emphasizing that the trace coordinate is independent of the length of the Bloch vector. A mixed but fully occupied doublet can have $|\mathbf{r}|=0$ and $r_0=1$. Conversely, a pure conditional state can have $|\mathbf{r}|=r_0<1$. Spin decoherence and escape are therefore distinct processes.

The conditional polarization of the surviving population is $\mathbf{s}=\mathbf{r}/r_0$ for $r_0>0$. Neither $r_0$ nor $|\mathbf{r}|$ is automatically equal to a measured magnetization. For a Hermitian observable $O=o_0 I+\mathbf{o}\cdot\boldsymbol{\sigma}$, its unnormalized contribution is $\mathrm{Tr}(O\rho)=o_0 r_0+\mathbf{o}\cdot\mathbf{r}$; a measurement normalized to surviving entities instead gives $o_0+\mathbf{o}\cdot\mathbf{s}$. This distinction is essential when comparing magnetic reversal, chemical recombination and trapping.

\subsection{A completely positive generator with irreversible escape}
Consider a Markovian model of the selected doublet with Hamiltonian $H=\hbar\boldsymbol{\Omega}\cdot\boldsymbol{\sigma}/2$. The vector $\boldsymbol{\Omega}$ specifies an angular frequency and is not assumed to be parallel to the population axis $z$. Internal jumps $|1\rangle\to|0\rangle$ and $|0\rangle\to|1\rangle$ occur at nonnegative rates $w_{10}$ and $w_{01}$, respectively. Let $\gamma_\varphi\ge 0$ be a pure-dephasing rate in this basis. With $\mathcal{D}[A]\rho=A\rho A^\dagger-\frac{1}{2}\{A^\dagger A,\rho\}$, the effective equation is
\begin{align}
\dot{\rho} &= -\frac{i}{\hbar}[H,\rho]+w_{10}\mathcal{D}[|0\rangle\langle 1|]\rho \nonumber \\
&\quad +w_{01}\mathcal{D}[|1\rangle\langle 0|]\rho+\frac{\gamma_\varphi}{2}\mathcal{D}[\sigma_z]\rho-\frac{1}{2}\{K,\rho\}.
\end{align}
The final term represents irreversible transitions to states outside the manifold. In the basis of the escape channels, take $K=k_0|0\rangle\langle 0|+k_1|1\rangle\langle 1|$, with $k_0,k_1\ge 0$. This term is not an ordinary trace-preserving dissipator on the doublet. Its physical origin can be made explicit by introducing orthogonal absorbing states $|a_0\rangle,|a_1\rangle$ in an enlarged space, and GKSL jump operators $\sqrt{k_i}|a_i\rangle\langle i|$. When there is no return from the absorbing states, the doublet block of the resulting trace-preserving dynamics obeys Eq.~(3). In this construction, the reduced evolution is completely positive and trace nonincreasing for any physical initial state. The same construction accommodates general positive $K$ by decomposing it into its eigenchannels; the expressions below use diagonal escape and internal jumps in the same specified basis.

Define the internal longitudinal and transverse rates, the population bias and the symmetric and differential escape rates by
\begin{align}
\Gamma_1 &= w_{10}+w_{01}, \quad b = w_{10}-w_{01}, \nonumber \\
\Gamma_2 &= \frac{\Gamma_1}{2}+\gamma_\varphi, \quad L = \frac{k_0+k_1}{2}, \quad l = \frac{k_0-k_1}{2}.
\end{align}
In the fixed order $\mathbf{v}=(r_0,r_x,r_y,r_z)^T$, direct expansion of Eq.~(3) gives $\dot{\mathbf{v}}=M\mathbf{v}$ with
\begin{equation}
M=\begin{pmatrix}
-L & 0 & 0 & -l \\
0 & -\Gamma_2-L & -\Omega_z & \Omega_y \\
0 & \Omega_z & -\Gamma_2-L & -\Omega_x \\
b-l & -\Omega_y & \Omega_x & -\Gamma_1-L
\end{pmatrix}.
\end{equation}
The off-diagonal escape terms in the first and last rows have the same sign. In particular, $\dot{r}_0=-Lr_0-lr_z=-k_0\rho_{00}-k_1\rho_{11}\le 0$. Escape also damps both transverse components at rate $L$ and contributes to longitudinal decay. Omitting these terms would not represent state-selective population removal and need not preserve Eq.~(2). The rate inequalities
\begin{equation}
\Gamma_1\ge |b|, \qquad \Gamma_2\ge \Gamma_1/2, \qquad L\ge |l|
\end{equation}
are sufficient for the physicality of the specified generator, because they are equivalent to nonnegative jump, dephasing and escape rates in this parametrization. They are not proposed as a characterization of every possible non-phase-covariant qubit generator. All entries of $M$ have dimensions of inverse time. In a different basis, both the Hamiltonian and dissipative operators must be transformed; diagonal escape and phase-covariant internal dissipation need not remain aligned.

\begin{figure}[t]
\centering
\includegraphics[width=\columnwidth]{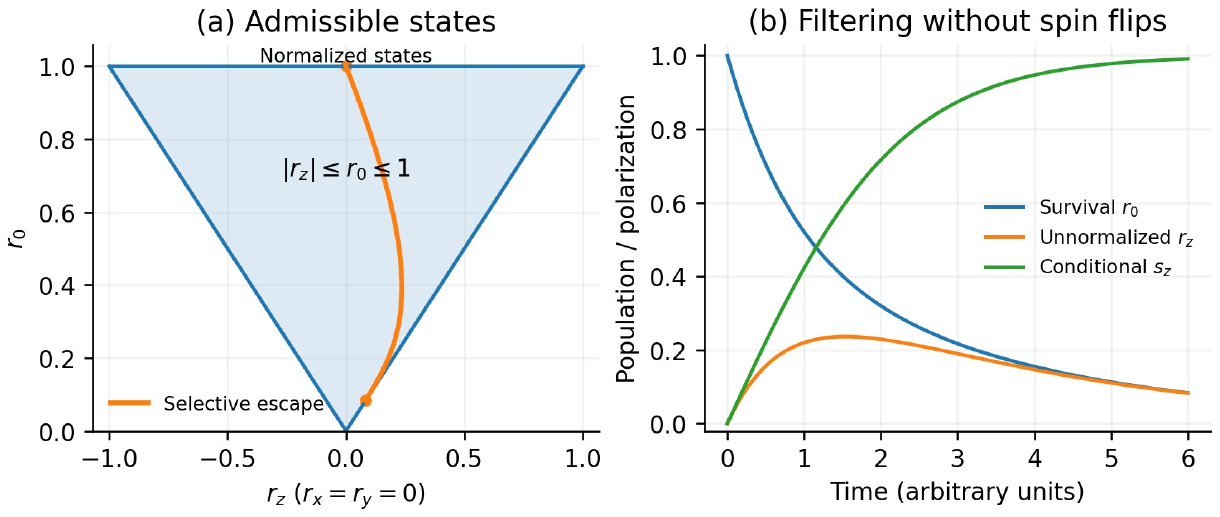}
\caption{Physical domain and selective escape. (a) Meridional section of the truncated state cone; the upper edge corresponds to unit trace. (b) Calculated example for an initially equal mixture with $k_0=0.3$, $k_1=1.2$ in inverse time units, and no coherent or internal dissipative evolution. The surviving population decreases while its conditional polarization grows. Curves are illustrative, not experimental data.}
\label{fig1}
\end{figure}

The conditional state obeys a nonlinear equation even when the unnormalized dynamics is linear. Differentiating $\mathbf{s}=\mathbf{r}/r_0$ gives
\begin{equation}
\dot{\mathbf{s}}=\boldsymbol{\Omega}\times\mathbf{s}-\mathrm{diag}(\Gamma_2,\Gamma_2,\Gamma_1)\mathbf{s}+(b-l)\mathbf{e}_z+l s_z \mathbf{s}.
\end{equation}
The common loss $L$ cancels from Eq.~(7), whereas selective loss does not. For example, without internal transitions or a Hamiltonian, an initially equal mixture has $p_0(t)=e^{-k_0 t}/2$, $p_1(t)=e^{-k_1 t}/2$, and $s_z(t)=-\tanh(lt)$. The polarization of the remaining population can increase even in the complete absence of spin flips. Figure~\ref{fig1} illustrates this filtering effect; interpreting such polarization as a longitudinal relaxation rate would conflate fundamentally different processes.

\subsection{Detailed balance and the conventional Bloch limit}
When the population basis coincides with the energy basis, let $E_1-E_0=\hbar\omega>0$ so that $H=-\hbar\omega\sigma_z/2$ (thus $\Omega_z=-\omega$). For a single equilibrium bath at temperature $T$, the rates satisfy $w_{01}/w_{10}=\exp(-\hbar\omega/k_B T)$, where $k_B$ is the Boltzmann constant. It follows that
\begin{equation}
\frac{b}{\Gamma_1}=\tanh\left(\frac{\hbar\omega}{2k_B T}\right)=r_z^{\mathrm{eq}}.
\end{equation}
In the absence of loss and transverse driving, $r_0=1$ and Eq.~(5) yields longitudinal recovery toward $r_z^{\mathrm{eq}}$ with $T_1=1/\Gamma_1$ and transverse coherence decay with $T_2=1/\Gamma_2$. The multiplication of $b$ by $r_0$ in Eq.~(5) reflects that only the occupation remaining in the doublet can be redistributed. In this Markovian model $T_2\le 2T_1$; this bound is not a statement that an experimentally measured Hahn-echo phase-memory time must coincide with an exponential $T_2$. With a drive transverse to the dissipator axis or with multiple reservoirs, Eq.~(8) cannot be imposed on the full driven generator as an equilibrium condition.

\section{Microscopic input and limits of reduction}
\subsection{System--bath coupling and spin relaxation}
The coefficients of Eq.~(5) may be phenomenological or derived from a specified microscopic model. Consider $H_{\mathrm{tot}}=H_S+H_B+\sum_\alpha A_\alpha\otimes B_\alpha$, with dimensionless system operators $A_\alpha$ and bath operators $B_\alpha$ of energy dimension. For a stationary equilibrium bath define
\begin{equation}
C_{\alpha\beta}(\omega)=\frac{1}{\hbar^2}\int_{-\infty}^{\infty}dt\,e^{i\omega t}\langle B_\alpha(t)B_\beta(0)\rangle_B.
\end{equation}
The correlation spectrum has dimensions of inverse time. In the weak-coupling, short-bath-memory and secular (or appropriately coarse-grained) limit, the eigenoperator decomposition of the system coupling leads to a GKSL generator \cite{ref7,ref8}. The matrix $C(\omega)$ is positive semidefinite at each frequency and obeys the thermal Kubo--Martin--Schwinger relation $C_{\alpha\beta}(-\omega)=e^{-\hbar\omega/k_B T}C_{\beta\alpha}(\omega)$. For a single Hermitian coupling operator, the downward and upward rates of an isolated doublet are, respectively,
\begin{equation}
w_{10}=|A_{01}|^2 C(+\omega), \qquad w_{01}=|A_{01}|^2 C(-\omega).
\end{equation}
The diagonal part gives $\gamma_\varphi=C(0)(A_{00}-A_{11})^2/2$ in the same convention. For multiple channels these expressions become the corresponding quadratic forms in the correlation matrix. If the bath is a harmonic oscillator continuum with scalar coupling, a spectral density is sufficient to specify the corresponding two-point correlation functions. For different materials, bath operators, correlation spectra and system matrix elements are different; a single numerical $J(\omega)$ is not common to molecular spins, dislocations and vortices.

A familiar example is a tunneling doublet with $H_S=-(\epsilon\sigma_z+\Delta\sigma_x)/2$, where $\epsilon$ is an energy bias and $\Delta$ a tunneling energy. A bath coupled to the localized coordinate through $A=\sigma_z/2$ has both longitudinal and transverse matrix elements in the energy eigenbasis when $\Delta\ne 0$. Its weak-damping limit gives population exchange and dephasing of the form above. The full spin-boson model, however, includes strong-coupling, non-Markovian and renormalization effects that cannot generally be represented by constant Bloch rates \cite{ref5,ref6}. The present construction supplements this established description with explicit absorbing channels and ensemble-level observables; it does not replace it.

In a molecular spin system, spin--phonon coupling originates from the dependence of the electronic spin Hamiltonian on normal-mode displacements. The linear term in this expansion produces one-phonon transitions, while higher-order interactions and virtual intermediate states contribute to two-phonon Raman relaxation. An Orbach process involves real occupation of excited spin levels and can often be represented by activated effective rates when these intermediate levels relax sufficiently rapidly. Its activation energy should not automatically be equated with a generic barrier for mechanical motion. First-principles spin relaxation calculations require material-specific spin Hamiltonians, phonon modes and coupling derivatives \cite{ref12,ref13}. We do not derive such quantities for the six systems considered here. In particular, the distinction between sequential transitions through real intermediate states and virtual two-phonon pathways must be preserved to avoid double counting.

\subsection{When can a multilevel system be reduced to a doublet?}
Projection onto a Hilbert-space doublet and elimination of a thermal bath are different operations. Suppose that the bath has already been eliminated and the system has a time-independent multilevel Liouvillian $\mathcal{L}$. Define superoperators $\mathcal{P}X=PXP$ and $\mathcal{Q}=\mathcal{I}-\mathcal{P}$, and let $x=\mathcal{P}\rho_S$, $y=\mathcal{Q}\rho_S$. Writing $\mathcal{L}$ in blocks gives $\dot{x}=\mathcal{L}_{PP}x+\mathcal{L}_{PQ}y$ and $\dot{y}=\mathcal{L}_{QP}x+\mathcal{L}_{QQ}y$. Integrating the second equation and substituting into the first yields the exact block identity
\begin{equation}
\dot{x}(t)=\mathcal{L}_{PP}x(t)+\mathcal{L}_{PQ}e^{\mathcal{L}_{QQ}t}y(0)+\int_0^t ds\,\mathcal{L}_{PQ}e^{\mathcal{L}_{QQ}(t-s)}\mathcal{L}_{QP}x(s).
\end{equation}
This formula exhibits memory and a possible initial-state contribution even when the full system dynamics is Markovian. If the eliminated block has rapidly decaying modes, with a suitable gap relative to retained rates, and if initial transients can be neglected, replacing $x(s)$ by $x(t)$ over the support of the kernel gives the approximate Schur complement $\mathcal{L}_{PP}-\mathcal{L}_{PQ}\mathcal{L}_{QQ}^{-1}\mathcal{L}_{QP}$. The inverse is justified only on a stable, invertible fast subspace; the Hamiltonian commutator alone generally has zero modes and cannot supply this inverse. If excited populations are long-lived, they must be retained or treated through the memory equation. An arbitrary algebraic elimination need not preserve complete positivity; the explicit jump construction in Section~II is an independently physical effective model, not a claim that every such projection yields Eq.~(5).

There is also a distinction between temporary depletion and genuine irreversible loss. If population can return from excited states, the trace of the doublet block may increase during relaxation. The sink model is suitable only on timescales where return is negligible, or where the observable is explicitly defined by first exit. These conditions prevent an interpretation of every decrease of a selected observable as trace loss.

\section{Molecular applications}
\subsection{Single-molecule magnets and molecular spin qubits}
Slow reversal of magnetization in single-ion and single-molecule magnets reflects anisotropy barriers, quantum tunneling and spin--lattice coupling \cite{ref2,ref3}. A two-state population model is useful when two low-lying configurations dominate the long-time magnetization and higher levels can be eliminated with adequate scale separation. The resulting $\Gamma_1(T,B)$ may contain direct, activated, Raman and tunneling-assisted contributions; their weights and temperature dependence are not determined by Eq.~(5). Close to resonances or when several crystal-field levels are populated, a multilevel model is required. A Kramers doublet at zero field also imposes symmetry restrictions on direct transitions driven by time-reversal-even perturbations, which can invalidate a generic nonzero constant rate.

Molecular qubits require simultaneous consideration of populations and coherence. At a magnetic clock transition, the first derivative of the energy splitting with respect to the relevant field component vanishes. Writing $\omega(B+\delta B)=\omega(B)+\omega'(B)\delta B+\omega''(B)\delta B^2/2+\cdots$ shows why first-order sensitivity can be suppressed without eliminating quadratic magnetic noise, other bath couplings or spin diffusion. Shiddiq et al.\ demonstrated this mechanism in the holmium polyoxometalate $\mathrm{HoW}_{10}$, obtaining coherence times up to $8.4~\mu\mathrm{s}$ at $5~\mathrm{K}$ \cite{ref14}. This is an experimental example of coherence protection, not evidence that every clock transition reaches the limit $T_2=2T_1$. A material-design strategy must distinguish the reduction of frequency sensitivity from suppression of spin--phonon transition matrix elements. In the regime of Section~II\,C, joint $T_1$ and $T_2$ measurements determine $\gamma_\varphi=1/T_2-1/2T_1$, providing a direct consistency check for the model.

\subsection{Spin-correlated radical pairs with selective recombination}
Photoinduced flavin radical pairs offer a molecular platform where coherent interconversion competes with reaction and spin relaxation \cite{ref4}. The full electronic spin space comprises one singlet and three triplet states, usually coupled to multiple nuclear spins \cite{ref10,ref11}. A two-state reduction to the singlet as state $|0\rangle$ and the zero-projection triplet as state $|1\rangle$ is justified only when the other triplet states are spectrally separated, dynamically inaccessible or otherwise demonstrated to have negligible contributions over the relevant reaction lifetime. Nuclear degrees of freedom may require explicit simulation or averaging over quasistatic configurations. We analyze the restricted model as a transparent benchmark, not a quantitative simulation of a specified flavoprotein.

In the singlet--triplet basis, a difference in local Zeeman or effective hyperfine fields can provide an off-diagonal mixing term. Take $H=\hbar(\Omega\sigma_x+\delta\sigma_z)/2$, where $\Omega$ is the mixing angular frequency and $\delta$ is the detuning. Let $k_S,k_T>0$ be recombination rates and $\gamma_\varphi\ge 0$ pure dephasing in the singlet--triplet basis. Neglect internal incoherent spin exchange to isolate coherent mixing; its inclusion is possible through Eq.~(5). The reaction term is the Haberkorn anticommutator with $K=k_S|S\rangle\langle S|+k_T|T_0\rangle\langle T_0|$ \cite{ref10}. More general reaction models may introduce reactive spin coupling and extra dephasing \cite{ref11}, which may alter the effective coefficients or require extended dynamics.

For an initially pure singlet, $\mathbf{v}(0)=(1,0,0,1)^T$. Set $a=(k_S+k_T)/2+\gamma_\varphi$. The integrated singlet and triplet product yields are
\begin{equation}
\Phi_S=k_S\int_0^\infty p_S(t)\,dt, \qquad \Phi_T=k_T\int_0^\infty p_T(t)\,dt.
\end{equation}
Because both escape rates are positive and these are the only loss channels, $\Phi_S+\Phi_T=1$. In Appendix~A we integrate the coupled Bloch equations to obtain the exact yield of this restricted model:
\begin{equation}
w_{\mathrm{mix}}=\frac{\Omega^2 a}{2(a^2+\delta^2)}, \qquad \Phi_T=\frac{k_T w_{\mathrm{mix}}}{k_S k_T+(k_S+k_T)w_{\mathrm{mix}}}.
\end{equation}
The quantity $w_{\mathrm{mix}}$ is an effective exchange coefficient for integrated residence times; it does not imply that the actual transient dynamics is a classical Markov process. The yield vanishes for zero mixing, and for very fast mixing it approaches $k_T/(k_S+k_T)$. For $k_S=k_T=k$, zero detuning and zero additional dephasing, Eq.~(13) reduces to $\Phi_T=\Omega^2/(2k^2+\Omega^2)$, consistent with integration of damped Rabi oscillations. A model that permits only precession about the population axis would yield no coherent conversion in this limit.

\begin{figure}[t]
\centering
\includegraphics[width=\columnwidth]{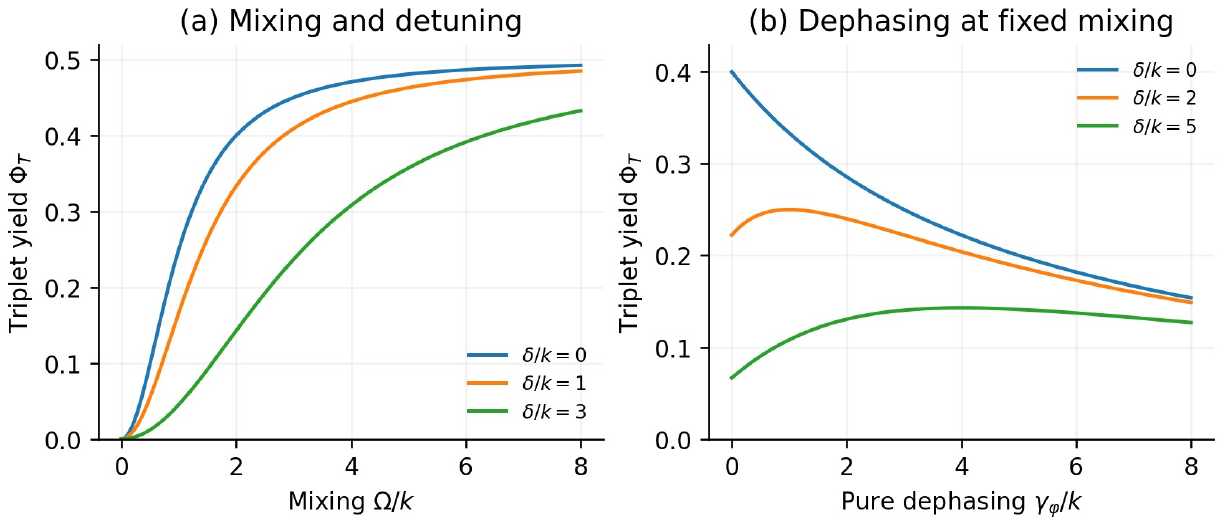}
\caption{Calculated triplet product yield from Eq.~(13), for equal singlet and triplet escape rates $k_S=k_T=k$. (a) Variation with mixing at zero additional dephasing for three detunings. (b) Dependence on additional dephasing at $\Omega/k=2$. The maximum at finite dephasing for sufficiently large detuning follows from the integrated two-state equations. Rates and frequencies are normalized by $k$; these are model curves.}
\label{fig2}
\end{figure}

Equation~(13) also distinguishes two effects of coherence loss. At resonance, increasing dephasing reduces the integrated yield. Away from resonance, increasing $a$ from values below $|\delta|$ increases $w_{\mathrm{mix}}$ and may enhance the yield until $a=|\delta|$; further broadening suppresses mixing. Thus maximizing the coherence time alone is not a universally optimal design rule for chemical yield. The relevant balance includes detuning, coherent mixing and reaction lifetime. If the detuning can be varied by a magnetic field or chemical substitution, the nonmonotonic dependence in Fig.~\ref{fig2} is a testable prediction of this two-state model. It does not establish its validity for any particular radical pair without a microscopic Hamiltonian and independently constrained rate parameters.

\section{Classical configurational relaxation and heterogeneous ensembles}
\subsection{Population reduction and dislocation relaxation}
When coherences can be neglected consistently, Eq.~(5) with no transverse Hamiltonian reduces to ordinary two-state population kinetics,
\begin{equation}
\frac{d}{dt}\begin{pmatrix} p_0 \\ p_1 \end{pmatrix} = \begin{pmatrix} -w_{01}-k_0 & w_{10} \\ w_{01} & -w_{10}-k_1 \end{pmatrix} \begin{pmatrix} p_0 \\ p_1 \end{pmatrix}.
\end{equation}
This is precisely the diagonal restriction of the quantum model and can also be postulated directly for classical configurations. It is not necessary to introduce a fictitious quantum coherence or identify classical viscous damping with $T_2^{-1}$. If coherent tunneling contributes to transitions, microscopic tunneling calculations may supply an effective rate under appropriate conditions \cite{ref5,ref6}. For instance, elimination of rapidly damped transverse components in the restricted Hamiltonian of Section~IV\,B gives the same algebraic exchange coefficient as Eq.~(13) when their dynamics is fast compared with the population evolution; this time-local approximation is distinct from the exact residence-time relation.

For a dislocation segment undergoing reversible kink-pair formation or hopping between neighboring metastable configurations, a shear stress can tilt the local energy landscape. If the energy difference is $\epsilon=\sigma V_{\mathrm{act}}$, with $\sigma$ the shear stress and $V_{\mathrm{act}}$ an effective activation volume, equilibrium population bias has the form $\tanh(\epsilon/2k_B T)$ with the lower-energy state assigned to $0$. The reversible anelastic response to a small oscillatory stress follows from linearizing the population equation about equilibrium. With one relaxation time $\tau$, the dissipative part of the compliance is proportional to
\begin{equation}
\frac{\omega_m\tau}{1+(\omega_m\tau)^2}, \qquad \tau^{-1}=w_{01}+w_{10}.
\end{equation}
The maximum occurs at $\omega_m\tau=1$ for the mechanical angular frequency $\omega_m$. Seeger's theory attributes the Bordoni relaxation to intrinsic dislocation kink-pair processes \cite{ref15}. A distribution of segment lengths, barriers and kinetics may broaden the peak relative to Eq.~(15); a broad experimental peak cannot be predicted from a single effective time alone. Irreversible breakaway can be represented by a sink if the measured population is defined as segments that have not yet escaped, but permanent loss cannot be assumed for reversible anelastic motion.

\subsection{Vortex dynamics in type-II superconductors}
A local vortex segment in a disordered pinning landscape may hop between two nearby metastable wells. Thermally activated rates with a drive-dependent barrier are reasonable local approximations to such motion. For a segment of length $L_p$ perpendicular to the current, the magnitude of the Lorentz force is $J\Phi_0 L_p$, with the superconducting flux quantum $\Phi_0=h/2e$. In a classical description, the vortex displacement and velocity respond to the pinning force, Lorentz force, viscous drag and possibly a transverse Hall force \cite{ref16,ref17}. These quantities are not in general components of a quantum Bloch vector. The collective creep of a current-carrying vortex system also changes the driving current and barrier over time.

To illustrate the distinction, consider an Anderson--Kim-like approximation $U(J)=U_0(1-J/J_c)$ and a relaxation law $\dot{J}=-C\exp[-U(J)/k_B T]$, with $C>0$ approximately constant in the considered range. Integration for $J(0)=J_c$ gives
\begin{equation}
J(t)=J_c\left[1-\frac{k_B T}{U_0}\ln\left(1+\frac{t}{t_c}\right)\right], \qquad t_c=\frac{J_c k_B T}{C U_0}.
\end{equation}
This illustrative logarithmic decay is valid only in the current range for which the assumed barrier and prefactor are appropriate. It arises from nonlinear feedback between current and barrier, not from a fixed two-state Bloch matrix. Collective pinning and quantum creep in extended vortex matter involve additional spatial correlations, elasticity and dissipation \cite{ref17}. The population mapping is therefore a local kinetic language, not a microscopic replacement for these theories. The comparative study of magnetic and superconducting critical phenomena \cite{ref1} motivates testing such analogies, while distinguishing equilibrium critical behavior from the kinetics of metastable configurations.

\subsection{Rate distributions and nonexponential dynamics}
For a finite-dimensional, time-independent generator, all linear observables are sums of exponentials, with polynomial prefactors in the case of Jordan blocks. A genuine asymptotic algebraic or logarithmic relaxation does not follow from a single stable constant matrix. Heterogeneous media provide a natural extension: an ensemble of independently relaxing local units with a continuous distribution of relaxation rates. For a normalized remaining relaxation amplitude $F(0)=1$, let
\begin{equation}
F(t)=\int_0^\infty d\lambda\,g(\lambda)e^{-\lambda t}, \qquad g(\lambda)\ge 0, \quad \int_0^\infty g(\lambda)\,d\lambda=1.
\end{equation}
Here $\lambda$ is a positive relaxation rate, not necessarily an escape rate, and $g$ is an observable-weighted distribution. Equation~(17) assumes contributions of the same sign relative to the equilibrium value, static heterogeneity and independent elementary relaxations. If the observable is magnetization, $F=(M-M_\infty)/(M_0-M_\infty)$ only when an equilibrium or long-time reference $M_\infty$ is well defined. There is no necessary connection between $F$ and the trace of a local density operator. The rate mixture is a sufficient mechanism for nonexponential relaxation, not a unique inference from it.

One useful diagnostic is the instantaneous logarithmic slope $h(t)=-d\ln F/dt$. Denoting by $\langle\cdot\rangle_t$ averages weighted by $g(\lambda)e^{-\lambda t}/F(t)$, differentiation yields
\begin{equation}
h(t)=\langle\lambda\rangle_t, \qquad \frac{dh}{dt}=-\left(\langle\lambda^2\rangle_t-\langle\lambda\rangle_t^2\right)\le 0.
\end{equation}
Thus a positive mixture of constant decay rates necessarily has a nonincreasing instantaneous relaxation rate. More generally $(-1)^m F^{(m)}(t)\ge 0$ for every nonnegative integer $m$ where the derivatives exist. Violations, after accounting for measurement noise, reference offsets and preparation, exclude this particular static positive-mixture hypothesis. Conversely, satisfying the inequalities does not establish microscopic independence or identify a unique microscopic mechanism. The mixture also need not define a Markov semigroup on the averaged degrees of freedom, even though its constituents do.

\begin{figure}[t]
\centering
\includegraphics[width=\columnwidth]{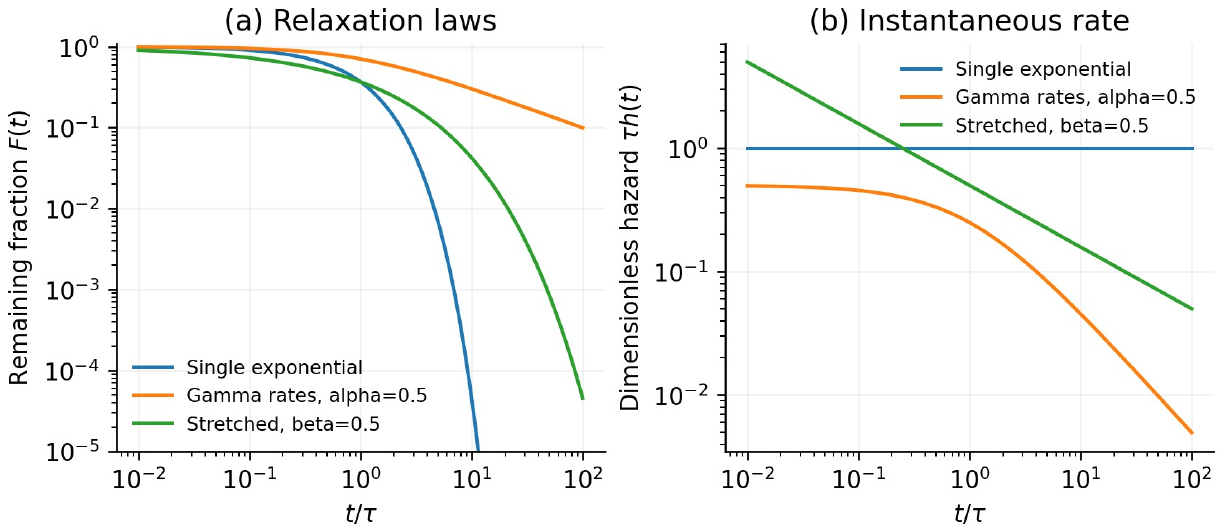}
\caption{Calculated relaxation amplitudes and instantaneous rates for an exponential, a gamma-distributed rate model and a stretched exponential. Model curves use dimensionless time and the parameters indicated in the legend. A finite interval of nonexponential kinetics is insufficient to determine a unique distribution.}
\label{fig3}
\end{figure}

An instructive exactly solvable rate distribution is a gamma distribution with shape $\alpha>0$ and scale $1/\tau$:
\begin{equation}
g(\lambda)=\frac{\tau^\alpha}{\Gamma(\alpha)}\lambda^{\alpha-1}e^{-\tau\lambda}, \qquad F(t)=\left(1+\frac{t}{\tau}\right)^{-\alpha}.
\end{equation}
Here $\Gamma(\alpha)$ is the Euler gamma function, not a relaxation rate. The instantaneous rate is $\alpha/(t+\tau)$. At late times $F\propto t^{-\alpha}$, whereas $-dF/dt\propto t^{-(1+\alpha)}$. At short times the function has a finite initial slope. Figure~\ref{fig3} compares this law with an exponential and a stretched exponential. The latter, $\exp[-(t/\tau)^\beta]$ with $0<\beta\le 1$, is also completely monotone and admits a positive rate-mixture representation. These models may be nearly indistinguishable over a restricted time window.

\subsection{Activation-barrier distributions and an exponent diagnostic}
An alternative parametrization uses local thermal rates $\lambda(E,T)=\lambda_a\exp(-E/k_B T)$ with a common attempt frequency $\lambda_a$. For a normalized barrier distribution $f(E)$ supported on $E\ge 0$, Eq.~(17) becomes
\begin{equation}
F(t,T)=\int_0^\infty dE\,f(E)\exp\left(-\lambda_a t e^{-E/k_B T}\right).
\end{equation}
The kernel changes rapidly near $E_c=k_B T\ln(\lambda_a t)$ when $\lambda_a t\gg 1$. If $f(E)$ varies slowly over an energy range of order $k_B T$, $F(t,T)\simeq\int_{E_c}^\infty f(E)\,dE$. This is the basis of $T\ln(t/\tau_a)$ scaling in activated magnetic relaxation \cite{ref18}, where $\tau_a=1/\lambda_a$. A roughly uniform $f(E)$ over a broad finite range gives an approximately logarithmic relaxation in the corresponding time window. For bounded barriers the asymptotic logarithmic decay must eventually terminate.

For an exponential distribution $f(E)=E_b^{-1}\exp(-E/E_b)$, the change of variable from $E$ to $\lambda$ gives
\begin{equation}
g(\lambda,T)=\frac{\alpha}{\lambda_a^\alpha}\lambda^{\alpha-1}, \quad 0<\lambda\le \lambda_a, \qquad \alpha=\frac{k_B T}{E_b}.
\end{equation}
Its exact relaxation amplitude is $F=\alpha(\lambda_a t)^{-\alpha}\gamma(\alpha,\lambda_a t)$, where $\gamma$ is the lower incomplete gamma function. At $\lambda_a t\gg 1$, $F\sim\Gamma(1+\alpha)(\lambda_a t)^{-\alpha}$. Therefore the magnitude of the relaxation rate has a power-law exponent
\begin{equation}
-\partial_t F\propto t^{-n(T)}, \qquad n(T)=1+\frac{k_B T}{E_b}.
\end{equation}
Equation~(22) provides an interpretable test: a linear increase of the late-time rate exponent with temperature, with intercept one, is compatible with an exponential high-barrier tail, subject to the assumptions above. It is not unique to that mechanism; temperature-dependent attempt rates, changing cluster populations, interactions, finite observation times and critical slowing can all affect the observed exponent. The extracted $E_b$ describes a distribution width, not necessarily a local activation energy. This distinction makes it possible to test whether an initial activated regime and a later broad-spectrum regime involve different energy scales.

\section{Reanalysis of relaxation in a Bi-substituted manganite}
Desnenko et al.\ \cite{ref19} studied magnetization relaxation in $\mathrm{Pr}_{0.4}\mathrm{Bi}_{0.3}\mathrm{Ca}_{0.3}\mathrm{MnO}_3$ ceramics after cooling in a field of $100~\mathrm{Oe}$. The reported waiting time before acquisition was $200~\mathrm{s}$. The analyzed temperatures extend from $5$ to $38~\mathrm{K}$, with an ordering temperature near $46~\mathrm{K}$ and an irreversibility temperature of $40.5~\mathrm{K}$. Their Figs.~2--3 distinguish an initial relatively rapid process (stage~I) and slower subsequent relaxation (stage~II). They associate these features with competing interactions and possible magnetic inhomogeneity or cluster formation; the measurements do not independently establish a unique microscopic cluster Hamiltonian. Jahn--Teller lattice distortions act primarily on orbital and lattice degrees of freedom, which may affect spin interactions via exchange and spin--orbit coupling, rather than serving as a generic source of spin-state degeneracy.

The original analysis fits the temperature dependence of the magnitude of the relaxation rate at a fixed time in stage~I to an Arrhenius expression, with activation energy $Q\simeq 1.1~\mathrm{meV}$ \cite[Fig.~4]{ref19}. This is a statement about the temperature dependence of the rate at that time, not a demonstration that magnetization is an exponential function of time. The ratio $Q/k_B\simeq 12.8~\mathrm{K}$ is within the experimental temperature range, so an Arrhenius factor remains temperature dependent at $T>Q/k_B$; however, the approximation of rare activated escape over a high barrier cannot be assumed there without further evidence. The numerical proximity of $Q$ to a reported antiferromagnetic exchange scale is suggestive but not proof of the identity of the microscopic process.

For stage~II, the published relation is a power law for the relaxation rate, not for the magnetization itself. To avoid ambiguity in the sign convention of the published normalized relaxation plot, define the positive accumulated change $R_{\mathrm{abs}}(t)=|M(t)-M(0)|/|M(0)|$ in a monotonic segment and write $\partial_t R_{\mathrm{abs}}=A'(T)t^{-n(T)}$. Integration between two strictly positive times gives
\begin{align}
R_{\mathrm{abs}}(t)-R_{\mathrm{abs}}(t_0) &= \frac{A'}{1-n}\left(t^{1-n}-t_0^{1-n}\right), \quad n\ne 1, \nonumber \\
R_{\mathrm{abs}}(t)-R_{\mathrm{abs}}(t_0) &= A'\ln(t/t_0), \quad n=1.
\end{align}
If the power law with $n>1$ persists asymptotically, the remaining change to a limiting value scales as $t^{-(n-1)}$. For $n\le 1$ a nonzero rate amplitude cannot persist indefinitely in a bounded monotonic observable; a later crossover is required. In particular, $n\simeq 1$ is compatible with a nearly logarithmic magnetization change over an intermediate window. No trace loss needs to be invoked to explain these forms.

\subsection{Temperature dependence of the stage~II exponent}
\begin{figure}[t]
\centering
\includegraphics[width=\columnwidth]{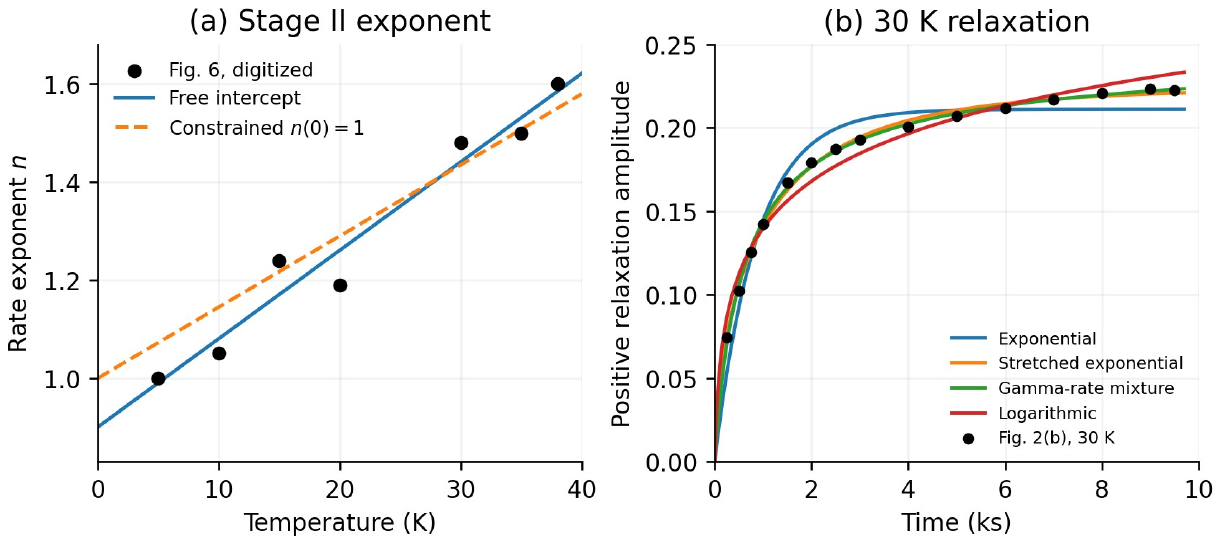}
\caption{Approximate reanalysis of published manganite data \cite{ref19}. (a) Seven marker centers digitized from Fig.~6 of Ref.~\cite{ref19}, with free-intercept and intercept-one regressions of $n(T)$. (b) Fifteen approximate amplitude values read from the $30~\mathrm{K}$ trace of Fig.~2(b) of Ref.~\cite{ref19}, and calculated fits using the models defined in Section~VI\,B. These points are derived from printed graphs; they are not independent new measurements and do not support a statistical estimate of experimental uncertainty.}
\label{fig4}
\end{figure}

To assess Eq.~(22), we digitized the seven marker centers in Fig.~6 of Ref.~\cite{ref19} using the linear temperature and exponent axes. The approximate values are $n=1.00, 1.05, 1.24, 1.19, 1.48, 1.50, 1.60$ at $T=5, 10, 15, 20, 30, 35, 38~\mathrm{K}$, respectively. Figure~\ref{fig4}(a) displays these values together with two least-squares lines. A free-intercept regression gives $n\simeq 0.900+0.0180T$ (with $T$ in kelvin); the slope corresponds to $k_B/(dn/dT)\simeq 4.8~\mathrm{meV}$. Enforcing the theoretical intercept $n(0)=1$ yields $n\simeq 1+0.0145T$ and $E_b\simeq 6.0~\mathrm{meV}$. The root-mean-square (RMS) deviations in $n$ are approximately $0.044$ and $0.065$, respectively.

The figure therefore suggests a distribution energy scale of order $5\text{--}6~\mathrm{meV}$, several times greater than the reported early-stage activation scale $Q$. The two estimates need not coincide: the latter is an apparent activation energy of an early rate, while the former is conditional on the distribution interpretation of the late-time exponent. The free intercept differs from unity, and the data are sparse with no uncertainties for the extracted exponents. Consequently the simple exponential barrier distribution is plausible as a scale-setting model but is not quantitatively established. The published text near Eq.~(3) of Ref.~\cite{ref19} contains numerical coefficients inconsistent with the plotted exponent trend; the present estimate uses the graph rather than relying on those coefficients. Original numerical data and clarification of the published parameterization are needed for a precise test.

\subsection{Comparison with the published relaxation at $30~\mathrm{K}$}
We also digitized representative points from the $30~\mathrm{K}$ curve in Fig.~2(b) of Ref.~\cite{ref19} over approximately $0.25\text{--}9.5~\mathrm{ks}$. The $30~\mathrm{K}$ trace is well separated from the other curves in the chosen window. Four candidate forms were fitted by unweighted least squares to the positive plotted amplitude: a single exponential $R_{\mathrm{abs}}=A(1-e^{-t/\tau})$; a stretched exponential $R_{\mathrm{abs}}=A\left[1-e^{-(t/\tau)^\beta}\right]$; a gamma-rate mixture $R_{\mathrm{abs}}=A\left[1-(1+t/\tau)^{-\alpha}\right]$; and the intermediate logarithmic form $R_{\mathrm{abs}}=A\ln(1+t/\tau)$. Here $t$ is the plotted time coordinate, not a reconstructed age including the waiting time. The trial models take the amplitude to vanish at the plotted origin. The scale parameters therefore depend on the assumed time origin, and a model with an additional preparation offset could change them. No experimental noise model or raw time series was available.

The broad-rate models describe this digitized curve better than the single exponential and the two-parameter logarithmic trial form. However, the stretched exponential and gamma-rate model are comparably successful within the available graphical resolution. The fitted free gamma shape, $0.695$, would give the late-time rate exponent $1.695$, larger than the approximate $30~\mathrm{K}$ value $n\simeq 1.48$ in Fig.~6 of the original work. A fit with the shape constrained to $\alpha=0.48$, inferred from the latter exponent, has only moderately larger residuals. This comparison supports a broad spectrum of rates as a useful hypothesis, while demonstrating that the detailed shape and asymptotic exponent cannot be uniquely inferred from the printed curve alone. The gamma-rate form in Eq.~(19) and the exponential barrier distribution in Eq.~(21) are different microscopic parametrizations; they share an algebraic asymptote under their respective conditions. The fit is not a direct fit of Eq.~(20) with a determined attempt frequency.

\begin{table}[t]
\caption{Descriptive comparison of fits to the digitized $30~\mathrm{K}$ curve. The amplitude $A$ is dimensionless and $\tau$ is in $\mathrm{ks}$. The RMS deviations refer only to the selected graph-derived points. Extra model parameters and unknown measurement uncertainties preclude formal model selection.}
\label{tab1}
\begin{ruledtabular}
\begin{tabular}{lcccc}
Model & $A$ & $\tau$ ($\mathrm{ks}$) & Shape & RMS deviation \\
\hline
Exponential & $0.211$ & $0.866$ & --- & $0.0100$ \\
Stretched exponential & $0.224$ & $1.007$ & $\beta=0.646$ & $0.0024$ \\
Gamma-rate mixture & $0.251$ & $0.415$ & $\alpha=0.695$ & $0.0021$ \\
Gamma-rate mixture, fixed shape & $0.275$ & $0.275$ & $\alpha=0.48$ & $0.0026$ \\
Logarithmic (finite window) & $0.0417$ & $0.0364$ & --- & $0.0076$ \\
\end{tabular}
\end{ruledtabular}
\end{table}

A more discriminating analysis would use the original magnetization series at every temperature with uncertainties, preparation times and a consistent baseline. Joint fits should compare single-rate, distributed-barrier, stretched-exponential and interacting-cluster models; derivative-based estimates should use uncertainty-aware smoothing rather than direct noisy numerical differentiation. The $T\ln(t/\tau_a)$ scaling of Eq.~(20) and the monotonicity diagnostic in Eq.~(18) provide complementary tests. A failure of scaling may indicate a temperature-dependent barrier distribution, changes in the magnetic phase fractions, or collective dynamics, but does not by itself determine which mechanism applies. Aging and waiting-time protocols could further discriminate quenched distributions from evolving correlated clusters. These tests offer a practical route to improving the interpretation of the two-stage relaxation observed in Ref.~\cite{ref19}.

\section{Scope of the common description}
Table~\ref{tab2} summarizes the useful correspondence between observables and reduced variables in the six platforms. The distinction between population transfer, selective escape and ensemble averaging avoids attributing different physical phenomena to the same phenomenological coefficient. The appropriate state space must be chosen before any comparison of fitted rates.

\begin{table*}[t]
\caption{Conditional applicability of the effective description. The listed quantities are not interchangeable microscopic parameters.}
\label{tab2}
\begin{ruledtabular}
\begin{tabular}{llll}
Platform & Retained variable or basis & Observable and minimal model & Main limitation \\
\hline
Molecular magnets & Low-lying magnetization doublet & Magnetization; population rates, Eq.~(5) & Real excited states, tunneling resonances, phonon pathways \\
Molecular qubits & Energy or computational doublet & $T_1$, $T_2$; coherent Bloch dynamics & Multilevel leakage, nonexponential dephasing \\
Radical pairs & $|S\rangle,|T_0\rangle$ when isolated & Product yields and survival, Eqs.~(12)--(13) & Other triplets, nuclear spins, reactive couplings \\
Dislocations & Two local metastable configurations & Anelastic response, Eqs.~(14)--(15) & Distributed lengths and barriers, collective glide \\
Vortices & Local neighboring pinning wells & Local hopping; macroscopic current, Eq.~(16) & Drive-dependent barriers and collective elasticity \\
Manganites & Ensemble of magnetic configurations & Magnetization, Eqs.~(17)--(23) & Interacting clusters, aging, temperature-dependent fractions \\
\end{tabular}
\end{ruledtabular}
\end{table*}

The classification gives several practical experimental distinctions. A change of conditional polarization among the survivors can be caused by selection rather than by spin flips. A clock transition protects a particular first-order coupling but need not suppress all dephasing. Radical-pair product yields depend on detuning as well as coherence and lifetime. Broad anelastic peaks and algebraic magnetic relaxation call for a distribution or a dynamical model beyond a single exponential, whereas a logarithmic vortex relaxation can originate from nonlinear evolution of the driving current. These conclusions can guide the selection of measurements and the construction of models, but material optimization requires independently measured or calculated microscopic parameters. None follows from identifying the damping constants of unrelated systems.

\section{Conclusions}
A generalized Bloch representation of a subnormalized two-state density operator is useful when the internal evolution, coherent mixing and escape channels can be separated. We derived a four-component generator from a completely positive enlarged-space master equation and identified its physical state cone and admissible rate constraints. For a restricted radical pair, explicit transverse mixing yields a closed integrated reaction-yield expression. It exhibits the competing effects of coherent mixing, detuning, dephasing and irreversible recombination, illustrating why maximizing coherence need not maximize a selected product yield.

The same representation has a classical population limit, but it does not imply that dislocation kinetics, vortex creep and spin--phonon relaxation share a microscopic bath. Time-independent two-state dynamics cannot account for arbitrary nonexponential macroscopic relaxation. Ensembles of local relaxators provide a controlled extension in which a distribution of activation barriers gives an algebraic tail and a temperature-dependent rate exponent. Reanalysis of the published manganite graphs suggests a characteristic barrier-distribution scale of order $5\text{--}6~\mathrm{meV}$, distinct from the reported early-stage activation energy of $1.1~\mathrm{meV}$. The available graph-derived points do not uniquely establish the rate distribution or exclude collective mechanisms. Full time-series analysis is needed to assess the quantitative hypothesis.

The scientific utility of the framework is thus not a universal microscopic law, but a constrained correspondence between distinct classes of relaxation. Its most useful consequences are the separation of trace loss from internal relaxation, consistency relations for quantum and classical rate equations, and experimental criteria for deciding when the two-state or static-ensemble description is insufficient.

\appendix

\section{Integrated radical-pair yield}
For the Hamiltonian and initial state of Section~IV\,B, write $x=r_x$, $y=r_y$, $z=p_S-p_T$. With $a=(k_S+k_T)/2+\gamma_\varphi$, the transverse equations are $\dot{x}=-ax-\delta y$ and $\dot{y}=\delta x-ay-\Omega z$. The population equations are $\dot{p}_S=-k_S p_S+\Omega y/2$ and $\dot{p}_T=-k_T p_T-\Omega y/2$. All components vanish at infinite time because both escape rates are positive. Define $X=\int_0^\infty x\,dt$, $Y=\int_0^\infty y\,dt$ and $P_i=\int_0^\infty p_i\,dt$. Integrating the transverse equations gives
\begin{equation}
X=-\frac{\delta}{a}Y, \qquad Y=-\frac{\Omega a}{a^2+\delta^2}(P_S-P_T).
\end{equation}
Using $p_S(0)=1$ and $p_T(0)=0$, the integrated population equations become
\begin{equation}
\begin{pmatrix} k_S+w_{\mathrm{mix}} & -w_{\mathrm{mix}} \\ -w_{\mathrm{mix}} & k_T+w_{\mathrm{mix}} \end{pmatrix} \begin{pmatrix} P_S \\ P_T \end{pmatrix} = \begin{pmatrix} 1 \\ 0 \end{pmatrix}.
\end{equation}
Inverting this matrix gives Eq.~(13) on multiplication by $k_T$. This derivation does not require adiabatic elimination of coherence; it is valid for the full transient solution of the restricted constant-coefficient model. The assumption $k_S,k_T>0$ excludes nondecaying dark-state sectors and ensures convergence of the residence-time integrals.

\section{Reproducibility of the illustrative calculations}
The generator in Eq.~(5) was checked by direct evaluation of the right-hand side of Eq.~(3) for $100$ randomly selected positive rate sets, Hamiltonians and physical initial density operators. The maximum absolute difference between the two evaluations of the four derivatives was below $2\times 10^{-15}$ in the chosen dimensionless units. The analytical triplet yield was also compared with the integrated matrix-exponential solution $-M^{-1}\mathbf{v}(0)$ for $100$ sets of positive loss and dephasing rates and arbitrary mixing and detuning. The maximum absolute difference was below $2\times 10^{-15}$. These numerical checks supplement the analytical derivation; the complete-positivity argument follows from the explicit absorbing-state construction, not from random sampling.

For Fig.~\ref{fig4}(a), graph marker centers were read from the linear axes of Fig.~6 of Ref.~\cite{ref19} and fitted by ordinary least squares, with and without a fixed intercept. For Fig.~\ref{fig4}(b), the published page was rendered at increased resolution; the vertical median of pixels belonging to the isolated purple $30~\mathrm{K}$ curve was determined within narrow columns about the selected times, using the lower linear amplitude axis (the broken upper axis was excluded). Calibration and color selection have finite graphical precision. The rounded values used for the fits are shown in Table~\ref{tab3}. No uncertainties or covariance estimates were assigned to these approximate extractions. This is a reproducible preliminary comparison, not a replacement for the original measurements.

\begin{table}[t]
\caption{Approximate values extracted from Fig.~2(b) of Ref.~\cite{ref19} for the $30~\mathrm{K}$ trace. Time is in $\mathrm{ks}$; amplitudes are dimensionless. The last digit is provided to reproduce the graphical fit and does not imply corresponding experimental precision.}
\label{tab3}
\begin{ruledtabular}
\begin{tabular}{cccccc}
$t$ & $R_{\mathrm{abs}}$ & $t$ & $R_{\mathrm{abs}}$ & $t$ & $R_{\mathrm{abs}}$ \\
\hline
$0.25$ & $0.0744$ & $2.0$ & $0.1792$ & $6.0$ & $0.2120$ \\
$0.50$ & $0.1024$ & $2.5$ & $0.1872$ & $7.0$ & $0.2168$ \\
$0.75$ & $0.1256$ & $3.0$ & $0.1928$ & $8.0$ & $0.2208$ \\
$1.00$ & $0.1424$ & $4.0$ & $0.2008$ & $9.0$ & $0.2232$ \\
$1.50$ & $0.1672$ & $5.0$ & $0.2072$ & $9.50$ & $0.2224$ \\
\end{tabular}
\end{ruledtabular}
\end{table}

\end{document}